\pdfoutput=1
\documentclass[10pt,conference]{IEEEtran}
\usepackage{cite}
\usepackage{amsmath,amssymb,amsfonts}
\usepackage{algorithm}
\usepackage{algpseudocode}
\usepackage{graphicx}
\usepackage{textcomp}
\usepackage[hyphens]{url}
\usepackage{float}
\usepackage{xspace}
\usepackage{booktabs}

\newcommand{\proj}{\textit{Duet}\xspace}
\title{Duet: Harmonizing Compute and Memory Demands for LLM Decoding}

\newcommand{\aff}[1]{\textsuperscript{#1}}
\author{%
  \begin{tabular}{c}
    {\normalfont\rmfamily\fontsize{11}{13.34}\selectfont
      Cong Guo\aff{1,$\ast$,$\dagger$}, Xuanzeng Song\aff{1,$\ast$}, Bowen Duan\aff{1}, Haoxuan Shan\aff{1}, Chiyue Wei\aff{1},} \\
    {\normalfont\rmfamily\fontsize{11}{13.34}\selectfont
      Yuzhe Fu\aff{1}, Adnan Aziz\aff{2}, Hai ``Helen'' Li\aff{1}, Yiran Chen\aff{1}} \\
    {\normalfont\rmfamily\normalsize
      \aff{1}Duke University\quad \aff{2}Meta} \\
    {\normalfont\rmfamily\normalsize
      \{cong.guo, xs167, bowen.duan, haoxuan.shan, chiyue.wei, yuzhe.fu\}@duke.edu} \\
    {\normalfont\rmfamily\normalsize
      adnanaziz@meta.com,\quad \{hai.li, yiran.chen\}@duke.edu}
  \end{tabular}%
}

\newcommand{\blfootnote}[1]{%
  \begingroup\renewcommand{\thefootnote}{}\footnote{#1}%
  \addtocounter{footnote}{-1}\endgroup}

\begin{document}
\maketitle
\blfootnote{$\ast$Equal contribution.\newline\hspace*{1em}$\dagger$Corresponding author: Cong Guo (cong.guo@duke.edu).}

\begin{abstract}
The autoregressive decoding phase dominates the cost of serving large language models, and production systems execute it under continuous batching and prefill--decoding disaggregation.
In this setting, the operators of a transformer block respond to batching in opposite ways.
The \emph{shared-weight} fully connected (FC) layers share weights across requests and become compute-bound as the batch grows, while the \emph{private-KV} attention operators stream a KV cache that is private to each request and remain memory-bound regardless of batch size.
Executed sequentially, each class leaves idle exactly the resource the other needs.
Current designs answer this by assigning the two classes to separate specialized devices, but resources cannot be shared across devices, so each must be provisioned for the peak demand of its own class.

We present \proj{}, a hardware--software co-design that serves both classes on a single array.
\proj{} introduces a \emph{fissionable systolic array}, whose row-wise fission lines partition the array into fragments matched to the batched GEMMs of the FC layers and the per-request GEMVs of the attention operators; an \emph{inner-block pipeline}, which decomposes a transformer block into four stages so that the two classes of different micro-batches overlap on one core; and a \emph{co-design exploration} that searches the fission-line placement jointly with the schedule, attaining near-flexible performance with roughly one fifth of the lines.
The execution time of a block thus shifts from the sum of the two stages toward their maximum, a gain drawn entirely from the compute and bandwidth bubbles that sequential execution leaves behind.
Across Llama-2-7B, Llama-2-13B, Qwen3-1.7B, and Llama-3.1-8B, \proj{} achieves average speedups of $13.29\times$ over a systolic array and $1.73\times$ over SAGAR, while reducing energy by $70.25\%$ and $25.99\%$ respectively. On a production serving trace, it further lowers the mean per-token latency by $12.5\times$ over SAGAR.
\end{abstract}
\section{Introduction}
\label{sec:intro}

Large language models (LLMs)~\cite{brown2020language,hugo2023llama,llama2024llama3,frantar2022gptq,jiang2023mistral_7b,deepseek2025deepseek_r1} have become a core workload across search~\cite{xiong2024search,suri2024use}, coding assistants~\cite{zhuo2024bigcodebench,xiong2025hlspilot,ziegler2024measuring}, conversational agents~\cite{achiam2023gpt,deepseek2025deepseek_r1}, and a growing set of enterprise services~\cite{vishwakarma2025can}.
As these models move into large-scale deployment, inference has become a major and growing share of their total compute cost, which puts serving efficiency at the center of both system and hardware design.
A well-known property of these models is their autoregressive nature~\cite{vaswani2017attention,katharopoulos2020transformers_are_rnns}: tokens are generated one at a time, and each token depends on all the tokens before it.
This divides inference into two phases with very different characteristics.
The \textit{prefill} phase processes the full input prompt in parallel and is compute-intensive.
The \textit{decoding} phase then generates output tokens one by one, and each step feeds only a single token into the model.
As a result, decoding severely underutilizes the hardware~\cite{patel2024splitwise,agrawal2023sarathi}, since the amount of work per step is small relative to the compute the device can provide.

This inefficiency is the root cause behind a large body of optimization work at both the system~\cite{yu2022orca,holmes2024deepspeed,zheng2024sglang,patel2024splitwise,zhong2024distserve,qin2024mooncake,xu2026ellm,wei2026optimus,jiang2026refit} and architecture~\cite{aubrey2026groq3lpx,duan2026eva,he2025papi,moon2025hybe,cheng2026gossamer,cheng2025ecco,shan2027vortex} levels.
Two system-level techniques are now standard in production serving.
\textit{Continuous batching}~\cite{yu2022orca,holmes2024deepspeed,zheng2024sglang} dynamically groups requests from many concurrent users so that their decoding steps execute together, raising the effective batch size seen by the hardware.
\textit{Prefill--decoding disaggregation}~\cite{patel2024splitwise,zhong2024distserve,qin2024mooncake} places the two phases on separate devices, so that each can be provisioned and scheduled independently.
Because decoding is so distinct from prefill, a class of decoding-oriented accelerators has emerged and is becoming a mainstream design direction.
Architectures such as Groq~\cite{aubrey2026groq3lpx} and Cerebras~\cite{lie2023cerebras} target the decoding phase directly and leave prefill to GPUs~\cite{aubrey2026groq3lpx,moon2025hybe}.
Architectural exploration for this regime is active and ongoing.

This study identifies a phenomenon in the decoding phase that current architectures do not exploit.
The observation builds directly on the two scheduling techniques above: disaggregation ensures that decoding runs on its own, and continuous batching ensures that a large number of requests, often tens to hundreds, are served together in a single decoding step.
Under this setting, the operators in a transformer layer respond to batching in opposite ways.
To make this precise, we classify operators not by their structural role as attention or feed-forward, but by whether they share operands across requests.

\begin{figure}[t]
  \centering
  \includegraphics[width=\linewidth]{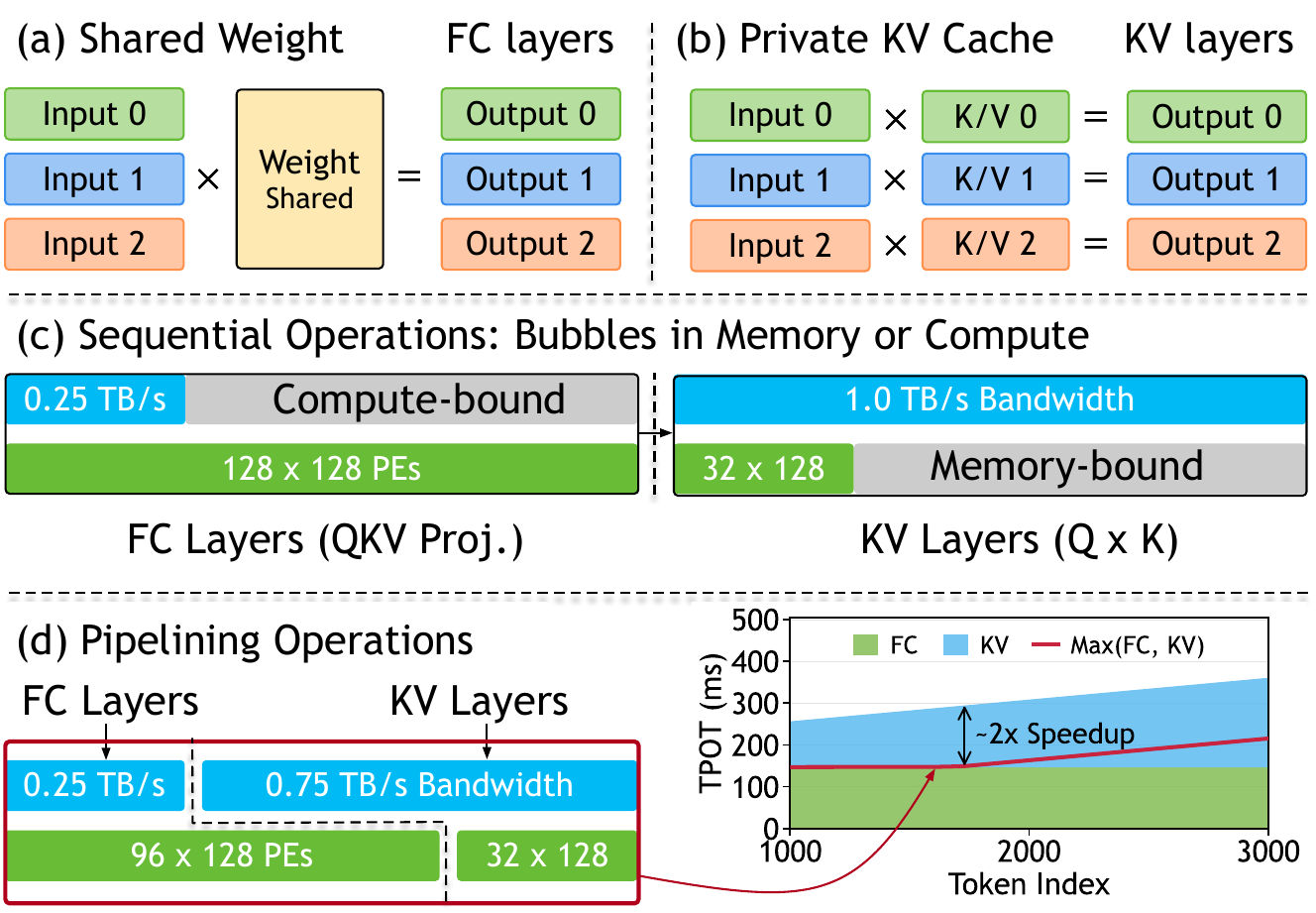}
\vspace{-20pt}
  \caption{Shared-weight and private-KV operators in LLM decoding.
  (a) FC layers share weights across requests, so batching brings reuse.
  (b) Attention operators take a private KV cache per request, so batching brings no reuse.
  (c) Executed sequentially, each operator leaves the other's resource idle.
  (d) Pipelining the two-on-one array overlaps compute and memory demands.}
  \label{fig:intro}
      \vspace{-15pt}
\end{figure}

The first class is \emph{shared-weight} operators, which correspond to the fully connected (FC) layers, including the QKV, output, and feed-forward projections, shown in Figure~\ref{fig:intro}(a). 
Their weights are shared across all requests, so a larger batch amortizes weight reuse across more work and raises utilization.
The second class is \emph{private-KV} operators, which are the operators inside the attention block, namely $S = Q \cdot K^\top$ and $S \cdot V$, shown in Figure~\ref{fig:intro}(b).
These operators take the KV cache as an operand, and because the KV cache is a dynamically generated activation that is private to each request, they share no operand across requests.
Every request must therefore be processed independently, and a larger batch brings no reuse.

From this contrast, we draw the central observation of this paper.
\textbf{As the batch size grows, the shared-weight operators become compute-bound}: they demand substantial compute but little bandwidth, and a large fraction of the memory bandwidth sits idle.
\textbf{The private-KV operators are the mirror image.}
They are memory-bound, demanding high bandwidth to stream KV caches~\cite{zhong2024distserve} while leaving most of the compute units idle.
The two classes are therefore complementary in exactly the resources they waste, and when they run sequentially, as in Figure~\ref{fig:intro}(c), each one leaves idle the resource that the other needs.
This raises a direct question: can each operator lend the other the resource it does not need, so that compute and bandwidth are used at the same time rather than in alternation?

Building on this, we propose \proj{}, a pipelining method for the LLM decoding phase that lets two operators with complementary resource profiles support each other on shared hardware, as shown in Figure~\ref{fig:intro}(d).
Rather than executing the two classes one after another, \proj{} runs them concurrently on the same array, so that the shared-weight operators occupy the compute units while the private-KV operators consume the memory bandwidth.
The execution time of a layer then shifts from the sum of the two, $T_{\text{FC}} + T_{\text{KV}}$, to their maximum, $\max(T_{\text{FC}}, T_{\text{KV}})$.
In the ideal case of perfectly balanced stages, this gives a $2\times$ improvement, which bounds what any pipelining scheme can achieve.
The gain comes at no additional resource cost: it is drawn entirely from the compute and bandwidth bubbles that sequential execution leaves behind.

Realizing this idea requires addressing three coupled challenges.
First, the two operators must run concurrently within a single array; a fully heterogeneous design, with separate units for each operator, cannot share idle resources across them and therefore cannot capture the benefit.
Second, LLM execution is inherently sequential: within a block, the operators run one after another in time, so placing them side by side in space requires a transformation from time to space.
Third, the mechanism is only efficient if hardware and software are designed together: a fully flexible array is unaffordable, while a constrained one is useful only under a schedule that works within its limits.

\noindent\textbf{Contributions.} This paper makes the following contributions:
\begin{itemize}
    \item We quantify an opportunity in LLM decoding: the shared-weight and private-KV operators have complementary resource demands, and when they run sequentially, each leaves the other's resource idle.
    \item \textbf{Architecture.} We propose a reconfigurable array that executes both operator types on the same silicon, so that the two classes occupy compute and bandwidth concurrently instead of contending for a single dataflow, and we explore how such reconfiguration should be structured for LLM decoding.
    \item \textbf{Pipelining.} We develop an inner-block pipeline tailored to the fissionable array, so that FC and KV operators of different micro-batches execute concurrently on non-uniform fragments. 
    \item \textbf{Co-design exploration.} We jointly explore the hardware and the schedule, searching where to place the fission lines and how to partition and order the work under that placement. The resulting design attains near-flexible performance with roughly one-fifth of the fission lines.
    \item We evaluate \proj{} on a range of LLMs and show that it achieves average speedups of $13.29\times$ over the systolic array and $1.73\times$ over SAGAR~\cite{samajdar2022self}, while reducing energy by $70.25\%$ and $25.99\%$ respectively. On a production serving trace, \proj{} also lowers the mean per-token latency (TPOT) by $12.5\times$ over SAGAR, because its faster iterations keep the decoding batch small.
\end{itemize}
\section{Background and Motivation}
\label{sec:background_and_moti}
\subsection{LLM Inference and System-Level Optimizations}

LLM inference is autoregressive.
The model generates one token per step, and each token depends on all tokens produced before it.
This splits inference into two phases with distinct characteristics.
The prefill phase consumes the entire input prompt at once and is compute-intensive.
The decoding phase then emits output tokens one at a time, feeding a single token into the model at each step~\cite{brown2020language,chowdhery2022palm,touvron2023llama2}.
Because the work per decoding step is small relative to the compute that existing devices such as GPUs provide, the decoding phase leaves most of the hardware idle~\cite{yu2022orca,kwon2023efficient_vllm,agrawal2024taming,jiang2025hexgen,duan2026eva}. 

Two system-level techniques are now standard in production serving, and together they define the execution setting assumed throughout this paper.

\textbf{Prefill--decoding disaggregation (PDD).}
PDD places the two phases on separate devices so that each can be provisioned and scheduled independently~\cite{zhong2024distserve,patel2024splitwise,qin2024mooncake,
jiang2025hexgen}.
For our purposes, its significance is that decoding runs on its own, free from interference by prefill work.
This is what makes a decoding-oriented accelerator a meaningful design point: the hardware sees only decoding-phase operators and can be specialized for them.

\textbf{Continuous batching (CB).}
CB dynamically groups requests from many concurrent users so that their decoding steps execute together~\cite{yu2022orca,kwon2023efficient_vllm,zheng2024sglang,
jiang2025thunderserve}.
Production deployments commonly reach batch sizes of tens to hundreds of requests.
Its significance here is that batch size becomes a meaningful axis in the decoding phase: a large number of requests are available to execute in parallel at every step.

\begin{figure}[t]
  \centering
  \includegraphics[width=0.95\linewidth]{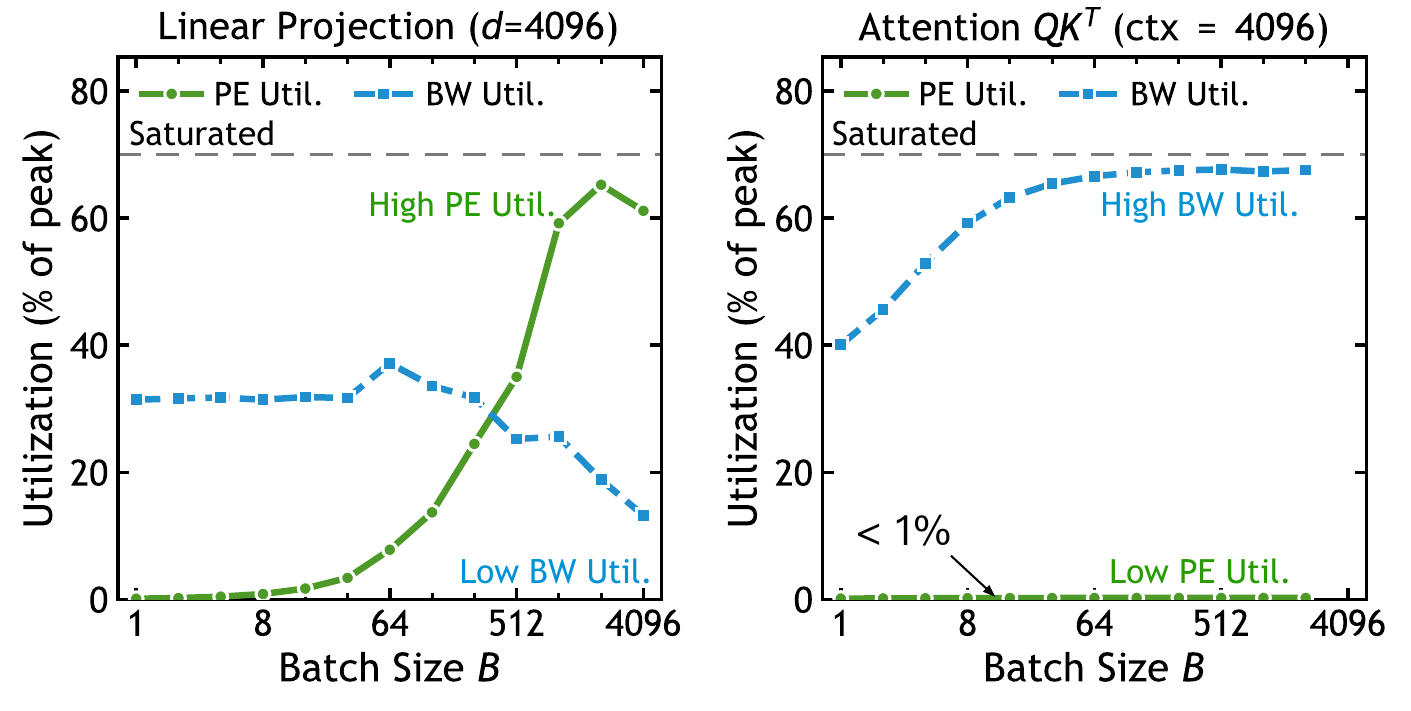}
      \vspace{-15pt}
  \caption{Hardware utilization of the two operator classes versus batch size during decoding, profiled in a real serving setting on an NVIDIA H100 NVL 
  (3.9\,TB/s bandwidth, 835\,FP16 TFLOPS) using PyTorch CUDA kernels.
  Utilization is reported as a fraction of these peaks.
  As the batch grows, the FC layers (left) approach full compute utilization while their bandwidth demand keeps dropping, whereas the KV layers (right) saturate the bandwidth with near-zero compute utilization and do not benefit from batching.
  Each class wastes exactly the resource the other needs.}
  \label{fig:bg-util}
  \vspace{-13pt}
\end{figure}

\subsection{Operator Characteristics in the Decoding Phase}

We refer to the two resulting classes as the \emph{FC layers} and the \emph{KV layers}, and define them below.

\textbf{FC layers (shared-weight).}
The fully connected layers, including the QKV, output, and feed-forward projections, share their weights across all requests in the batch, as shown in Figure~\ref{fig:intro}(a).
Batching amortizes each weight fetch over $B$ rows of work, so compute grows as $O(B)$ while the weight traffic stays constant, and arithmetic intensity rises with the batch size~\cite{pope2023efficiently,agrawal2023sarathi}.
At the batch sizes that CB delivers, these operators are compute-bound: they occupy the compute units almost fully, while the fraction of peak bandwidth they consume falls~\cite{yu2022orca,kwon2023efficient_vllm,zheng2024sglang,jiang2025thunderserve}.

\textbf{KV layers (private-KV).}
The operators inside the attention block, $S = Q \cdot K^\top$ and $S \cdot V$, take the KV cache as an operand, as shown in Figure~\ref{fig:intro}(b).
The KV cache is a dynamically generated activation that is private to each request, so these operators share no operand across requests~\cite{kwon2023efficient_vllm,zhao2024atom}.
Each request remains an independent GEMV regardless of the batch size, and arithmetic intensity stays near unity~\cite{heo2024neupims}.
These operators are memory-bound: they saturate the memory bandwidth while leaving most of the compute units idle~\cite{kamath2025pod}.

\textbf{Characterization.}
Figure~\ref{fig:bg-util} makes this contrast concrete by sweeping the batch size on an H100 NVL.
The compute utilization of the FC layers rises toward saturation while their bandwidth demand falls, since added requests reuse the same weights rather than reading more from memory.
This measurement is conservative: even though the GPU spreads the work across many SMs, the bandwidth utilization still drops sharply as the batch grows.
On a large systolic array, which keeps weights and activations on chip and reuses them across the array, the off-chip bandwidth demand of the FC layers would fall further still~\cite{jouppi2017datacenter,chen2016eyeriss}.
The KV layers behave in the opposite way: their bandwidth is already saturated while their compute utilization stays near zero, because every request streams its own KV cache.
Increasing the batch size drives the two apart rather than together, one bounded by compute and the other by bandwidth.

This divergence stems from whether an operand can be shared across requests and persists across models and batch sizes when CB supplies a large batch.

\begin{figure}[t]
  \centering
  \includegraphics[width=\linewidth]{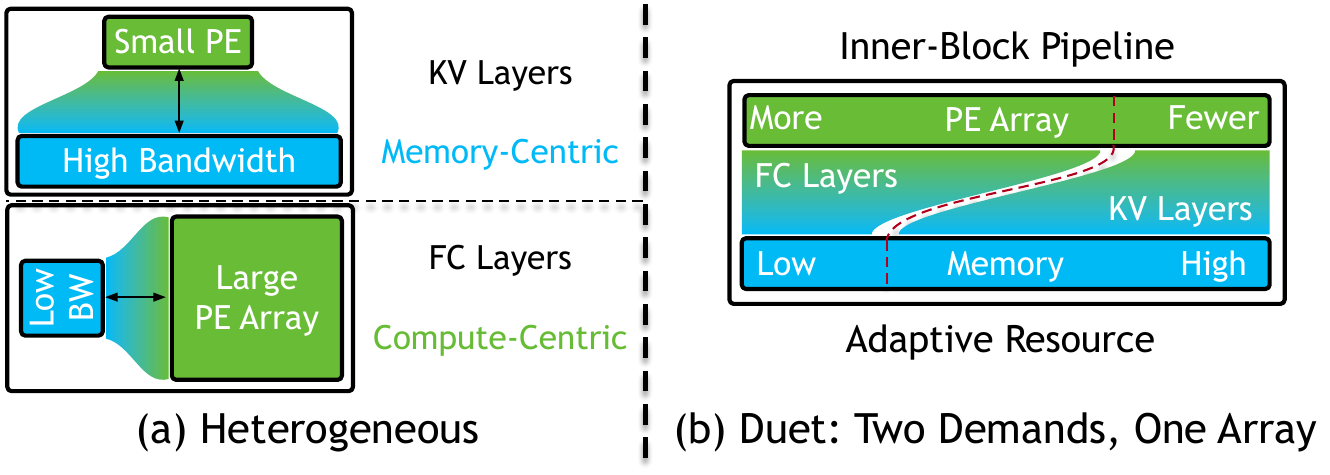}
      \vspace{-20pt}
  \caption{Two ways to serve the complementary operator classes.
  (a) Current practice is heterogeneous: a memory-centric accelerator serves the KV (attention) layers and a compute-centric array serves the FC layers, requiring two separate devices.
  (b) \proj{} serves both classes on a single array, adaptively dividing its compute and bandwidth between them.}
  \label{fig:bg-hetero}
  \vspace{-13pt}
\end{figure}

\subsection{Prior Approaches: Heterogeneous Hardware}
\label{subsec:prior_hetero}
The two operator classes place opposite demands on hardware, so a natural response is a specialized accelerator for each (Figure~\ref{fig:bg-hetero}(a)): a memory-centric device with high bandwidth for the KV layers and a large compute array for the FC layers.
While most production serving still runs on homogeneous GPU fleets and absorbs the idle resources, the most sophisticated proposals, in both industry and academia, pursue this separation~\cite{patel2024splitwise,zhong2024distserve,qin2024mooncake,jiang2025thunderserve,jiang2025hexgen,jiang2026hexgen3,park2024attacc,heo2024neupims,seo2024ianus,abts2020think,lie2023cerebras}.

\textbf{Phase-level separation.}
Prefill--decoding disaggregation is adopted in large-scale deployments~\cite{zhong2024distserve,patel2024splitwise,qin2024mooncake}, and decoding-oriented accelerators such as Groq and Cerebras~\cite{abts2020think,lie2023cerebras} scale on-chip SRAM bandwidth instead of relying on HBM, reaching roughly $80$\,TB/s~\cite{abts2022groq} and $21$\,PB/s~\cite{lie2024wafer} against a few TB/s of HBM on a GPU~\cite{choquette2023nvidia}.
They are paired with GPUs that handle the compute-bound prefill phase~\cite{aubrey2026groq3lpx}.

\textbf{Operator-level separation.}
Architectural work applies the same principle within decoding: processing-in-memory designs~\cite{ding2023haima,zhou2022transpim,park2024attacc} execute the KV layers near memory, while the FC layers stay on compute-centric accelerators~\cite{heo2024neupims,seo2024ianus,jouppi2017datacenter}.

\textbf{The limitation.}
Such designs can run the two classes concurrently, so utilization alone is not the problem~\cite{park2024attacc,heo2024neupims,seo2024ianus}; the cost lies in provisioning.
Each device must be sized for the peak demand of its own class, even though the two classes never peak on the same resource~\cite{patel2024splitwise,zhong2024distserve}, and resources left idle on one device cannot be reclaimed by the other~\cite{zhu2025nanoflow,masood2026rapid}.
A single array that shares its compute and bandwidth between the two classes can therefore serve both with less hardware, which is the direction we take in \proj{}.

\subsection{Motivation: Complementary Demands}

The two operator classes waste precisely the resource the other requires.
While the FC ops occupy the compute units, the memory bandwidth sits idle; while the KV ops stream the KV cache, the compute units sit idle~\cite{heo2024neupims,kamath2025pod,zhu2025nanoflow}.
Executed sequentially, a block takes $T_{\text{seq}} = T_{\text{FC}} + T_{\text{KV}}$, leaving a bandwidth bubble during $T_{\text{FC}}$ and a compute bubble during $T_{\text{KV}}$.
If the two classes execute concurrently on the same array, the execution time is bounded below by $T_{\text{overlap}} \gtrsim \max(T_{\text{FC}}, T_{\text{KV}})$, approaching but not reaching a $2\times$ improvement, since sharing the array requires yielding part of the compute that the FC ops would otherwise use at full utilization.
The gain still requires no additional compute units and no additional bandwidth; it comes from resources that sequential execution would otherwise leave unused~\cite{kamath2025pod,zhu2025nanoflow}.

Figure~\ref{fig:bg-hetero}(b) shows the alternative.
Rather than provisioning a separate accelerator for each class, a single array serves both, adaptively dividing its compute and bandwidth between them so that the FC layers drive the compute units while the KV layers drive the memory bandwidth.

Crucially, this sharing cannot be reproduced by heterogeneous hardware as discussed previously.
Our position follows from this.
Both classes must share a single array, so that the compute units and the memory bandwidth of the same hardware are consumed at the same time.
\textbf{The key idea is to make the heterogeneity local to a single core, adapting the resource split within one array to the demands of each operator, rather than duplicating two heterogeneous devices at the system level.}
This principle is the central departure from prior heterogeneous designs, and it shapes each of the challenges below.

\subsection{Challenges}
\label{subsec:challenges}
Sharing a single array between the two classes, as in Figure~\ref{fig:bg-hetero}(b), is conceptually simple but raises challenges that span the full stack, from the algorithmic execution model down to the hardware and its design cost.
We group them into three.

\textbf{C1: No pipeline exists inside a transformer block.}
In the original execution model, LLMs offer no opportunity to run the KV and FC layers in parallel: within a block, the operators execute in strict sequence under read-after-write dependencies, so concurrency must be created rather than exploited~\cite{vaswani2017attention}.
Pipeline parallelism suggests a way forward, but most schemes are block-wise, pipelining across transformer blocks~\cite{aminabadi2022deepspeed,borzunov2022petals,jiang2026pipelilt}.
NanoFlow~\cite{zhu2025nanoflow} overlaps operators within a block on a GPU by splitting the batch into nano-batches, but it does so in software over identical SMs.
We therefore need an inner-block pipeline that the hardware supports directly.
This is further complicated by the internal structure of a block: the KV layer is sandwiched between FC layers, lying both before it and after it, so the pipeline must organize the block into multiple coordinated stages.

\textbf{C2: Conventional array supports only one operator type.}
A conventional systolic array is organized around a single dataflow~\cite{kung1982systolic}.
Weight-stationary mapping is efficient for the batched GEMM of the FC layers, but inefficient for the per-request GEMV of the KV layers, which reuse no weights and require a different reduction pattern~\cite{jouppi2017datacenter,heo2024neupims}.
Prior reconfigurable arrays were developed mainly for CNNs and do not target this pair of operators~\cite{chen2016eyeriss,kwon2018maeri,ghodrati2020planaria,samajdar2022self,guo2020balancing}.
Software overlap such as NanoFlow can only assign whole SMs to each class, and an SM running memory-bound attention still leaves most of its compute idle; closing this gap requires a finer hardware partition.
Running both classes concurrently on one array therefore requires a new reconfigurable, or fissionable, organization that supports the two operator types at the same time, rather than switching between them across phases.

\textbf{C3: Efficiency, in both hardware and scheduling.}
Supporting two operator types on one array can be costly if done naively, and the benefit is not automatic.
On the hardware side, a straightforward reconfigurable design carries a large area and wiring overhead~\cite{ghodrati2020planaria,samajdar2022self}, so the flexibility must be provided at low hardware cost.
On the software side, the benefit only materializes under the right schedule: the partition of the array between the two classes determines whether the pipeline stays balanced, and $T_{\text{KV}}$ grows with context length while $T_{\text{FC}}$ does not, so the two drift apart as sequences lengthen~\cite{park2024attacc,heo2024neupims,kamath2025pod}.
The two sides are coupled: the hardware's partitions bound the available schedules, and the schedules determine which partitions are worth building, so the two must be explored as one design space.

\begin{figure*}[t]
  \centering
  \includegraphics[width=\linewidth]{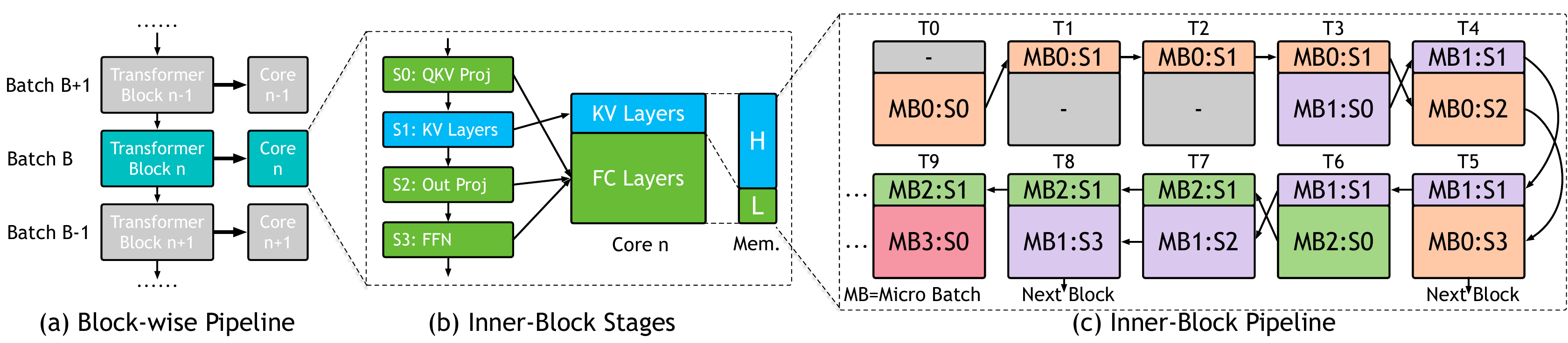}
      \vspace{-20pt}
  \caption{From block-wise pipelining to \proj's inner-block pipeline. (a) Block-wise pipelining runs whole blocks on separate cores. (b) \proj splits a block into four stages. (c) Four micro-batches (MB0--MB3) fill the pipeline so that an FC stage and the KV stage overlap each step.}
  \label{fig:pipeline}
      \vspace{-10pt}
\end{figure*}

\section{Inner-Block Pipeline}
\label{sec:pipeline}

This section presents the software side of \proj: an inner-block pipeline that overlaps the FC and KV layers within a block.

\subsection{Block-wise Pipelining}
\label{subsec:blockwise}

Pipeline parallelism is a standard technique in LLM serving, but most schemes operate at the granularity of a whole transformer block~\cite{aminabadi2022deepspeed,borzunov2022petals}, and software overlap within a block runs on uniformly provisioned GPU SMs~\cite{zhu2025nanoflow}.
As shown in Figure~\ref{fig:pipeline}(a), consecutive blocks $n{-}1$, $n$, and $n{+}1$ are mapped to different cores, and different batches flow through them concurrently: while core $n$ processes batch $B$ at block $n$, core $n{-}1$ processes batch $B{+}1$ at block $n{-}1$.
This overlaps work across blocks, but each core still executes a whole block alone.

The limitation is granularity.
Within a single block, the FC and KV layers run one after another on the same core, and block-wise pipelining never breaks this order: at any instant a core is either doing FC work or KV work, leaving the other resource idle.
Capturing the complementary demands of the two types requires overlapping them \emph{inside} a block, which block-wise pipelining cannot express.

\subsection{Splitting a Block into Stages}
\label{subsec:split}

To create overlap inside a block, we decompose the block into a sequence of stages.
As shown in Figure~\ref{fig:pipeline}(b), a transformer block comprises four stages: the QKV projection (S0), the KV layers that compute attention $Q\cdot K^\top$ and $S\cdot V$ (S1), the output projection (S2), and the feed-forward network (S3).
Three of these are FC layers (S0, S2, S3) and one is the KV layer (S1).

A key structural fact shapes the pipeline: the KV layer is sandwiched between FC layers, lying both before it (S0) and after it (S2, S3) rather than on one side to be traded against it in a single step.
A simple two-stage, FC-versus-KV overlap therefore does not fit the block.
What is required is a multi-stage pipeline, here four stages, that respects the dependency chain $\text{S0}\rightarrow\text{S1}\rightarrow\text{S2}\rightarrow\text{S3}$ while still overlapping the FC and KV stages of different work items.

Each stage is mapped onto a single core, so that an FC stage and the KV stage can occupy the core's compute units and memory bandwidth at the same time.
How the core sustains both dataflows concurrently is the subject of Section~\ref{sec:arch}; here we establish only the stage decomposition the hardware must serve.

\subsection{Micro-batch Pipelining}
\label{subsec:microbatch}

A multi-stage pipeline needs several work items in flight at once.
We obtain them by splitting the serving batch into micro-batches: a batch of size $64$, for example, is divided into four micro-batches of $16$ (MB0--MB3).
Each micro-batch traverses the four stages in order under a read-after-write dependency, and consecutive micro-batches are staggered by one stage.

Figure~\ref{fig:pipeline}(c) traces the schedule.
MB0 executes S0 at $T_0$ and advances one stage per step as the next micro-batch enters S0 behind it, so once the pipeline fills, one micro-batch computes attention (S1) on the KV region while another runs an FC stage (S0, S2, or S3) on the FC region.
This is the overlap that block-wise pipelining cannot express; a micro-batch that completes S3 proceeds to the next block.

The stages are not equal in length: the KV stage, which streams a per-request KV cache that grows with context, is markedly slower than the compute-bound FC stages.
An unbalanced pipeline stalls the faster stages behind the slower one, so balancing it is itself a scheduling problem, which we address in Section~\ref{sec:codesign}
\section{\proj: Fissionable Systolic Array}
\label{sec:arch}

A conventional array executes a single dataflow, which reduces the inner-block pipeline of Section~\ref{sec:pipeline} to sequential execution. The pipeline instead needs different regions of one array to serve the FC and KV stages simultaneously, which \proj achieves through array fission.

\subsection{Array Organization}
\begin{figure}[t]
  \centering
  \includegraphics[width=0.95\linewidth]{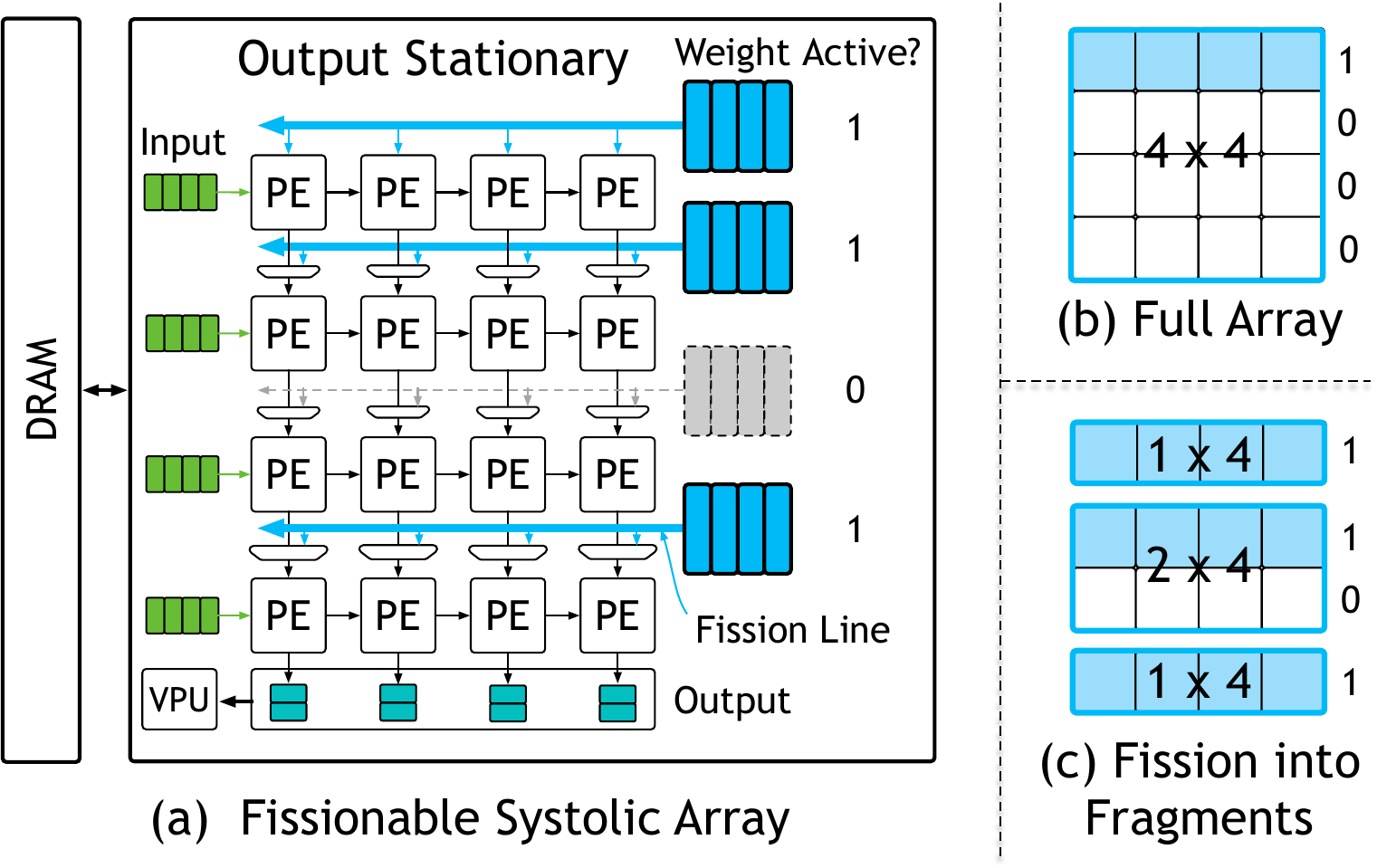}
      \vspace{-12pt}
  \caption{The fissionable systolic array in \proj.
  (a) Fissionable systolic array; (b) full array; (c) fission into fragments.}
      \vspace{-10pt}
  \label{fig:array}
\end{figure}

\proj is built on an output-stationary systolic array, shown in Figure~\ref{fig:array}(a).
Weights are streamed into the array from the top, and input activations enter from the left, while each column accumulates its output in place.
The accumulated results are drained at the bottom into a vector unit (VPU), which performs softmax, activation, normalization, and quantization, as is common practice in accelerators for transformer inference~\cite{jouppi2017datacenter,heo2024neupims,guo2022ant,guo2023olive,guo2025transitive,hu2025mant}.
The array is backed by off-chip memory, typically HBM, from which weights and KV caches are fetched.

\subsection{Fission into Fragments}
\label{subsec:fission}

To serve two stages at once, the array is partitioned into independent sub-arrays we call \emph{fragments}.
The partition is controlled by \emph{fission lines} placed between adjacent rows: a line that is set separates the rows above and below it into different fragments, while an unset line leaves them joined.
The state of all lines forms a \emph{fission mask} that defines the current partition.

Each fragment behaves as an independent, shorter output-stationary array: it receives its own weights from the top and produces its own outputs at the bottom, while each row receives its own input activations, streamed in from the left.
A fragment therefore executes one stage on its own, and fragments of different sizes execute different stages concurrently.
A wide fragment provides the compute an FC stage needs, while a narrow fragment suffices for the memory-bound GEMV of the KV stage.

The mask makes the partition programmable.
With no line set, the array remains a single monolithic $n\times n$ array, as in Figure~\ref{fig:array}(b).
Setting the mask to $1101$ splits the $4\times4$ array into three fragments of $1\times4$, $2\times4$, and $1\times4$, as in Figure~\ref{fig:array}(c), which allows the FC and KV stages of the inner-block pipeline to occupy the same array at the same time.
The physical fission-line positions are fixed at design time by the exploration of Section~\ref{sec:codesign}, while the mask is part of the runtime array configuration, one bit per line, so reconfiguration only switches pre-built connections without rewiring.
The scheduler sets this configuration once per scheduling period, i.e., a decoding iteration, and only when the batch size changes; it takes effect at a block-wise synchronization point where no fragment has work in flight, so the model needs no change.

\subsection{Tiling on the Fragments}
\label{subsec:tiling}

\begin{figure}[t]
  \centering
  \includegraphics[width=\linewidth]{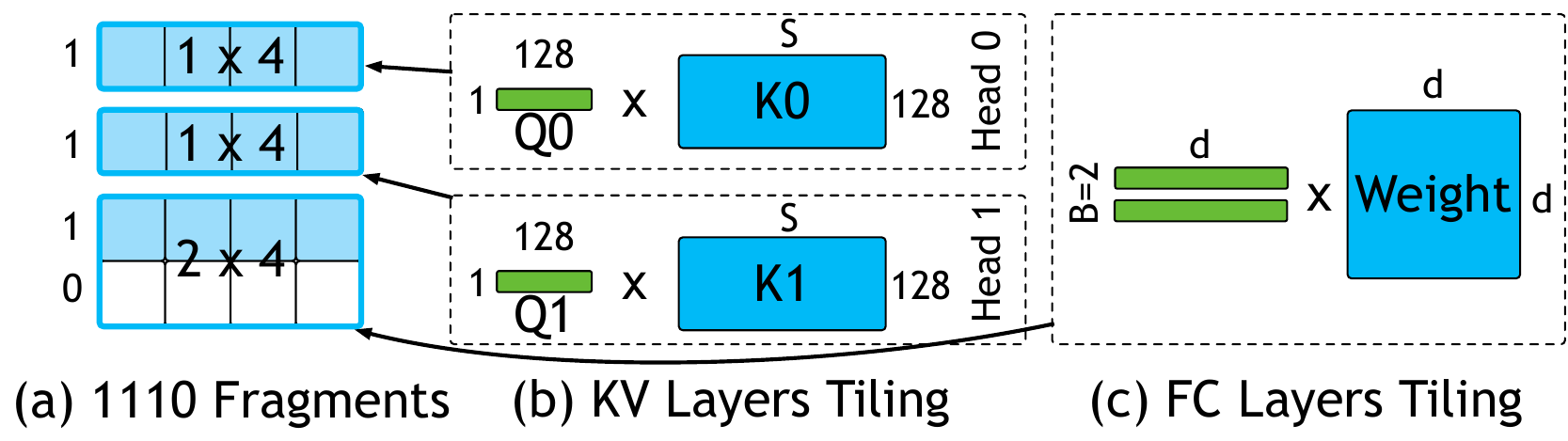}
    \vspace{-15pt}
  \caption{Tiling of the two layer types onto fragments.
  (a) Fragments under mask $1110$; (b) each KV-layer GEMV maps to a $1\times4$ fragment; (c) the batched FC GEMM maps to a wider fragment.}
      \vspace{-15pt}
  \label{fig:tiling}
\end{figure}

The fission mask is chosen to match how the two stage types tile onto the array, shown in Figure~\ref{fig:tiling}.

\textbf{KV layers.}
The attention computation of a single request is a GEMV: a query vector of length $128$ multiplied by that request's key matrix of shape $128\times S$, where $S$ is the context length.
Because the KV cache is private to each request, this shape does not change with batch size; a larger batch simply produces more independent GEMVs.
Each GEMV therefore maps onto a narrow fragment one row high, as in Figure~\ref{fig:tiling}(b), where two attention heads occupy two separate $1\times4$ fragments.
Widening the fragment would not help, since there is no second operand row to fill it.

\textbf{FC layers.}
The FC computation shares one weight matrix across all requests, so the activations of multiple requests stack into a single wider GEMM, as shown in Figure~\ref{fig:tiling}(c).
The batch dimension supplies the rows that the KV layers lack, and the tile grows with the batch size.
An FC stage is therefore assigned a taller fragment, such as the $2\times4$ fragment in Figure~\ref{fig:tiling}(a), retaining the reuse that makes these layers compute-bound.

\textbf{Output handling.}
Because the array is output-stationary, each fragment accumulates its results in place and drains them only once at the end of a tile.
Output bandwidth is therefore unchanged by fission: partitioning does not increase the volume or rate of results leaving the array, so no additional output path is required and draining continues to overlap with computation as in a monolithic array.
The only difference is in post-processing, where the VPU applies the appropriate operations to each fragment's output according to the fission mask, distinguishing KV-layer results from FC-layer results.

This correspondence between tiling and fission is why a small number of fragment sizes suffices in practice.
A \proj core typically operates with two kinds: narrow fragments for the KV GEMVs and a wide one for the batched FC GEMM, which also keeps the drain path simple since the VPU distinguishes only two output categories.
The mechanism supports finer partitions, but decoding does not call for them: the two layer types tile in only these two ways, so additional levels would add control without adding utilization.
\section{Hardware--Software Co-design Exploration}
\label{sec:codesign}

The pipeline of Section~\ref{sec:pipeline} and the fissionable array of Section~\ref{sec:arch} establish that the KV and FC layers can overlap on one array, but turning that possibility into an efficient design cannot be done from either side alone.
On the hardware side, the goal is to reduce overhead, which for \proj means reducing the number of fission lines implemented; on the software side, the goal is to keep the pipeline balanced, which determines the fragment shapes the schedule asks for.
This section therefore explores the array and the schedule as one unified design space.

\begin{figure}[t]
  \centering
  \includegraphics[width=\linewidth]{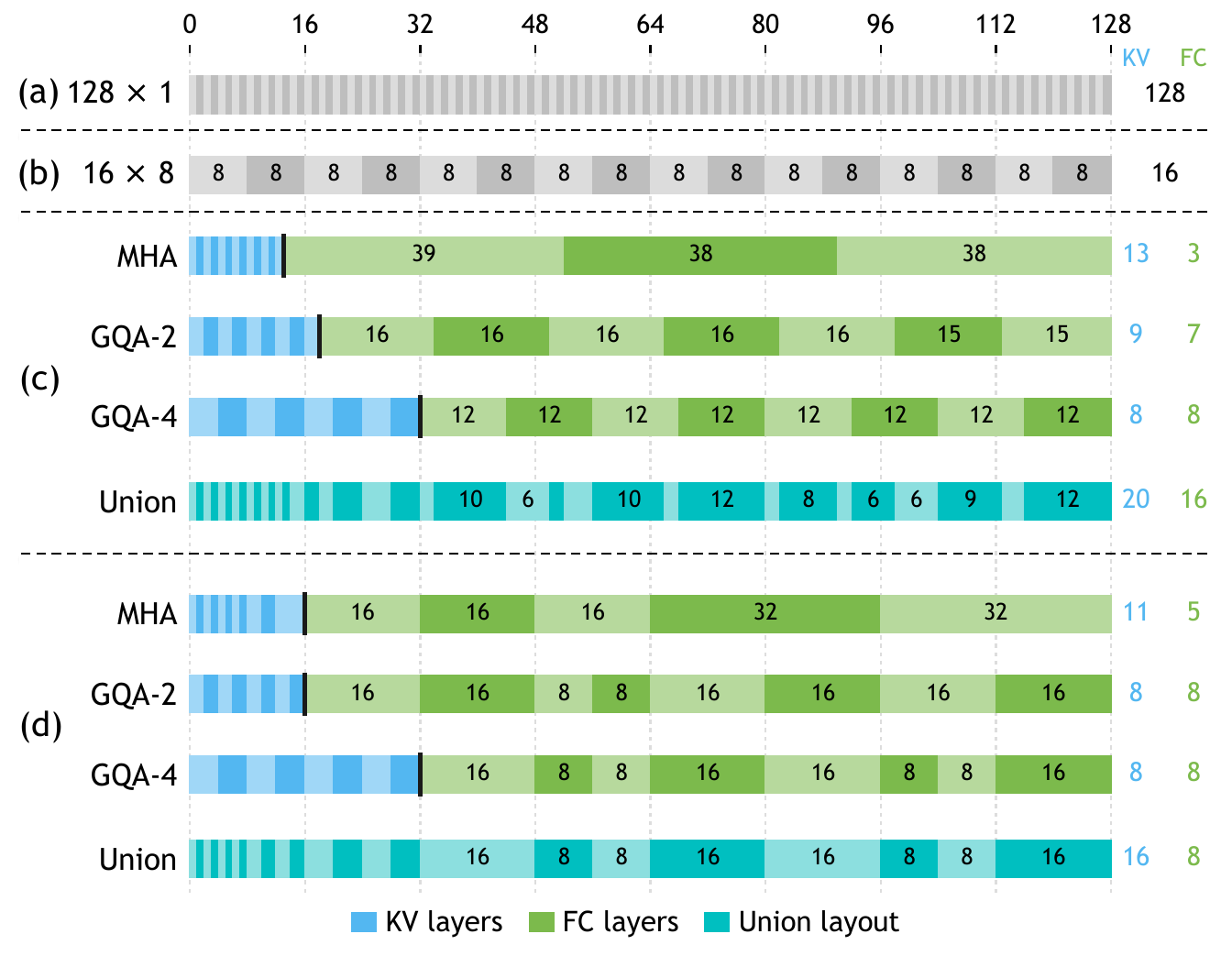}
      \vspace{-20pt}
    \caption{Fission-line placement on a $128$-row array.
    (a) Fully flexible placement with one fragment per row (\proj-128);
    (b) uniform placement with sixteen $8$-row fragments (\proj-U);
    (c) unconstrained per-variant layouts for MHA, GQA-2, and GQA-4, followed by the union of their fission boundaries;
    and (d) power-of-two fragment granularity set-constrained layouts and their aligned union, which forms the final \proj-O design.
    The numbers on the right report the numbers of KV and FC fragments.}
        \vspace{-15pt}
  \label{fig:dse}
\end{figure}

\subsection{The Limits of Uniform Placement}
\label{subsec:uniform}

\textbf{Full flexibility is unaffordable.}
Consider an array with $n_{row} = 128$ rows and a fission line at every row, shown in Figure~\ref{fig:dse}(a).
Every row boundary is a possible cut, so the array can take any shape the schedule requests; we call this configuration \textbf{\proj-128}, the pipeline performance upper bound.
However, each line carries its own supply path, control, and drain logic, so the cost scales with $n$.
Most of that cost buys nothing: LLM serving delivers large batches, so the FC layers run in tall fragments that reuse one weight stream across many rows, and \proj's pipeline keeps those rows occupied.
Cutting every row apart discards precisely the reuse that makes the FC layers efficient.

\textbf{Bandwidth caps the number of active fragments.} Even with 128 fragments configured, memory bandwidth limits how many can be active simultaneously.
Each active fragment needs its own supply path for its FC weights or KV cache. Input activations are not counted: all fragments share a single column of inputs broadcast from the left (Figure~\ref{fig:array}), so their traffic is negligible and independent of the partition.
If an active fragment consumes $\rho$ bytes per cycle, a provisioned bandwidth $BW$ at frequency $f$ supports
\begin{equation}
m = \left\lfloor \frac{BW}{f\,\rho} \right\rfloor
\label{eq:m}
\end{equation}
active fragments.
With $w=8$-bit quantization, a fragment spanning the array width $n_{col}=128$ consumes $\rho = n_{col}\,w = 128$ bytes per cycle, so at \( f = 500 \) MHz and \( BW = 1 \) TiB/s, Eq.~\eqref{eq:m} gives \( m = 16 \).
In practice $m \ll n_{row}$: implementing more than $m$ usable lines cannot increase the fragments in flight, only the ways to choose among them.

\textbf{Uniform placement breaks the pipeline.}
Given $m = 16$, the natural choice is to space the lines evenly, giving sixteen fragments of eight rows each, as in Figure~\ref{fig:dse}(b).
We call this organization \textbf{\proj-U}, which minimizes hardware overhead.
It matches the bandwidth exactly yet loses most of \proj's benefit: in our evaluation, it loses up to $97.76\%$ of the pipeline improvement of the flexible array.

The cause is the KV layers.
A fragment is a single supply path carrying a single stationary operand, and every attention head reads its own $K$ and $V$, so heads cannot share a fragment.
Under multi-head attention, a head occupies one row of an eight-row fragment and the remaining seven idle, giving $1/8$ utilization in the attention region.
The KV stage is thus starved of fragments while the FC region holds more rows than its reuse requires, and the two stages can no longer be balanced.

This also explains why a GPU captures the opportunity only partially: even with software overlap~\cite{zhu2025nanoflow}, its identically provisioned SMs are the uniform placement of \proj-U written into the hardware.
Neither extreme works: fine uniform placement pays for flexibility the FC layers do not need, while coarse uniform placement denies the KV layers the granularity they do.
The placement must instead be \emph{non-uniform}, and we need a search algorithm to determine it, balancing pipeline efficiency against hardware overhead.

\subsection{Searching a Non-Uniform Placement}
\label{subsec:dse}

To find that placement, we characterise what each layer type asks of the array, then search the space with a simulator; the results appear in Section~\ref{subsec:dse_eval}.

\textbf{A common form.}
Both layer types are matrix multiplications, and we describe them with the same $M \times K \times N$ notation, where $M$ is the number of rows a fragment must hold.
$M$ is the only dimension that concerns the placement.

\textbf{FC layers.}
The FC layers are one large GEMM.
The micro-batch supplies $M = b$ rows against a shared weight matrix, so $M$ is large and grows with batch.
One tall fragment therefore serves them, and the FC region consumes few fission lines.

\textbf{KV layers.}
The KV layers are many small GEMMs issued concurrently, one per key--value head, and their shape depends on the attention variant.
Multi-head attention (MHA) gives every query head its own key--value pair, so each GEMM degenerates to a GEMV with $M = 1$ and a block issues $H$ of them.
Grouped-query attention (GQA)~\cite{ainslie2023gqa}, now standard in production models~\cite{yang2025qwen3,llama2024llama3}, lets $G$ query heads share one key--value head, so those $G$ queries stack into one GEMM with $M = G$ and a block issues $H/G$ of them.
The group size thus plays the same role for the KV layers that the micro-batch plays for the FC layers: it is the dimension along which rows share a single stationary operand, and MHA is the case $G = 1$ where no sharing occurs.
Because group sizes are small, the KV layers present a small $M$ and issue many concurrent GEMMs, so the attention region needs many fission lines.

\textbf{Matching $M$ to the placement.}
A fragment of $h$ rows running a GEMM of $M$ rows is fully utilised only when $h = M$.
If $h > M$, the remaining rows idle and utilisation falls to $M/h$; if $h < M$, the GEMM spreads across several fragments and consumes that many entries from the budget of $m$.
Fragment height is therefore not a matter of more or less but of matching the $M$ the layer presents, and the two layer types present opposite values: large for FC, small for KV.
No uniform height can match both, so the placement must be non-uniform.

\textbf{Pipeline model.}
The steady-state interval is $T_{\text{pipe}} = \max(T_{\text{FC}}, T_{\text{KV}})$, so the pipeline runs fastest when the two stages take comparable time, which ties the placement to the schedule.
The FC stage shortens as it is given more rows, while the KV stage shortens only until attention runs out of fragments to supply, after which further rows do not help.
The balance point therefore moves with the context length, which lengthens the KV stage alone, and with the attention variant, which sets how many rows attention can use.
The micro-batch size, by contrast, scales both stages in roughly the same proportion, so it has little effect on the balance and is chosen mainly against pipeline fill and drain.

\begin{algorithm}[t]
\caption{Placement search for one attention variant}
\label{alg:dse}
\begin{algorithmic}[1]
\Require rows $n$; bandwidth $BW$, frequency $f$, per-fragment rate $\rho$
\Require group size $G$; heads $H$; contexts $\mathcal{S}$; micro-batches $\mathcal{B}$
\Ensure layout $P^\star$ minimizing simulated time
\State $m \gets \lfloor BW / (f\rho) \rfloor$ \Comment{fragment budget}
\State $best \gets \infty$
\For{$A \gets G, 2G, \ldots, \min(H, (m-1)G)$}
  \State $k_{\text{KV}} \gets A / G$ \Comment{one fragment per KV head}
  \State $k_{\text{FC}} \gets m - k_{\text{KV}}$
  \ForAll{$F \in \textsc{Partitions}(n - A,\; k_{\text{FC}})$}
    \State $P \gets [G]^{k_{\text{KV}}} \mathbin\Vert F$
    \State $c \gets \operatorname{GeoMean}_{S \in \mathcal{S}} \; \min_{b \in \mathcal{B}} \textsc{Simulate}(P, S, b)$
    \If{$c < best$}
      \State $best \gets c$
      \State $P^\star \gets P$
    \EndIf
  \EndFor
\EndFor
\State \Return $P^\star$
\end{algorithmic}
\end{algorithm}

\textbf{Hardware model.}
To identify the balance point across these effects, we simulate \proj under an arbitrary fission pattern: a layout is given as an ordered list of fragment heights summing to $n_{row}$, and the simulator executes the inner-block pipeline of Section~\ref{sec:pipeline} on that layout, modeling each operator individually while tracking per-fragment supply against the bandwidth of Equation~\eqref{eq:m} and accounting for pipeline fill and drain. Any placement, uniform or not, can thus be evaluated directly rather than through a closed-form approximation.

\textbf{Search.}
Following the pipeline of Section~\ref{sec:pipeline}, and without loss of generality, we place the KV layers at the top of the array and the FC layers below, so a layout is determined by the row at which attention ends and how the remaining rows are divided.
Algorithm~\ref{alg:dse} states the search, with the fragment budget $m$ following from the provisioned bandwidth.
For each attention variant, the attention region is enumerated in multiples of $G$, fixing how many fragments attention consumes; the remaining budget goes to the FC region, whose rows are partitioned left to right; and each candidate is scored by simulating it across the context lengths and micro-batch sizes the deployment must serve.

\textbf{Per-variant optimum.}
Figure~\ref{fig:dse}(c) shows the layouts the search returns for multi-head, two-way, and four-way grouped-query attention when each is optimised on its own.
All three spend the full budget of sixteen fragments and all three are non-uniform, but split it differently between the two regions.
Under MHA, the attention fragments are one row tall, so covering the heads takes thirteen of the sixteen and leaves only three for the FC layers, which run in very tall fragments.
Larger group sizes widen each attention fragment, so the same coverage costs fewer: nine at $G = 2$ and eight at $G = 4$, freeing seven and eight respectively for FC.
This is the trend the placement rule predicts, since attention claims $M$ rows per fragment and its share of the array grows with $M$ while its share of the budget falls.

\textbf{The union.}
A single array must serve all three variants, so the lines it implements are the union of the boundaries the three layouts require.
Taking that union directly gives the bottom row of Figure~\ref{fig:dse}(c): $20$ boundaries in the attention region and $16$ in the FC region, $36$ in total, more than twice what any one variant uses.
The excess lies not in the attention region, where the variants nest by construction, but in the FC region, where three independently chosen partitions of the same rows agree nowhere.

\subsection{Aligning the Cross-Variant Union}
\label{subsec:alignment}
The union in Figure~\ref{fig:dse}(c) already reduces fragments relative to \proj-128, but we can do better. Its irregular fragments (e.g., 6, 9, 10) are not easily reusable across models or workloads, which limits scalability and hurts performance: the first FC fragment, for instance, can only merge with 34 rows, so a micro-batch size of 32 cannot fully utilize it. We therefore restrict fragment widths to the \textbf{power-of-two fragment set} $\mathcal{A} = \{1,2,4,8,16\}$, the natural granularities of the attention variants: $1$ for MHA heads, the group sizes $2$ and $4$ for GQA, and their power-of-two continuations for the FC region. This restriction also reduces hardware complexity and bounds the search space. At runtime, a model may merge any number of adjacent fragments, so activated widths need not belong to $\mathcal{A}$; two adjacent $16$-row fragments, for example, form one $32$-row FC fragment. Applying this restriction to the search yields \proj-O, shown in Figure~\ref{fig:dse}(d): compared to Figure~\ref{fig:dse}(c) it further reduces the fragment count, cuts memory usage by $1.5\times$, and delivers better performance through the alignment of micro-batch tile sizes.
This on-demand, non-uniformly distributed layout is our final co-designed configuration, \proj-O, which we use throughout the evaluation below.
\section{Evaluation}
\label{sec:eval}
\textbf{Baselines.}
We compare \proj-O with four baselines: Systolic Array (SA)~\cite{kung1979systolic}, Planaria~\cite{ghodrati2020planaria}, SAGAR~\cite{samajdar2022self}, and \proj-U.
The systolic array achieves on-chip data reuse through interconnection with adjacent processing elements (PEs) and serves as the shared computational foundation for \proj and the two reconfigurable baselines.
Planaria is a coarse-grained reconfigurable architecture that partitions a $128\times128$ array into sixteen $32\times32$ systolic subarrays.
These subarrays can be dynamically combined or separated to support different levels of spatial parallelism and multi-tenant execution.
SAGAR, on the other hand, provides finer-grained reconfiguration using 1,024 $4\times4$ systolic cells.
Configurable bypass links allow each cell to receive operands either from adjacent cells or directly from SRAM, enabling flexible array sizes and aspect ratios.

We evaluate two variants of our own design.
\textbf{\proj-U} places the fission lines \emph{uniformly}, dividing the array into equal-height fragments as described in Section~\ref{subsec:uniform}, and executes the KV and FC layers serially.
\textbf{\proj-O} is the \emph{optimized} placement returned by the design-space exploration of Section~\ref{subsec:dse}, executing the two layer types concurrently under the pipeline of Section~\ref{sec:pipeline}.
Unless stated otherwise, \proj-U runs \emph{without} the inner-block pipeline and \proj-O runs \emph{with} it.

\begin{table}[t]
\centering
\caption{Hardware configuration and post-synthesis results.}
     \vspace{-8pt}
\label{tab:config}
\resizebox{0.98\columnwidth}{!}{%
\begin{tabular}{lcccc}
\toprule
\textbf{Configuration} & \textbf{Systolic Array} & \textbf{Planaria} & \textbf{SAGAR} & \textbf{\proj-O} \\
\midrule
Process Node      & 28\,nm & 28\,nm & 28\,nm & 28\,nm \\
Frequency         & 500\,MHz & 500\,MHz & 500\,MHz & 500\,MHz \\
PE Array          & 128$\times$128 & 128$\times$128 & 128$\times$128 & 128$\times$128 \\
Buffer Capacity   & 3\,MiB & 3\,MiB & 3\,MiB & 3\,MiB \\
DRAM Bandwidth    & 1\,TiB/s & 1\,TiB/s & 1\,TiB/s & 1\,TiB/s \\
\midrule
Area (mm$^2$)     & 10.236 & 13.803 & 11.732 & {11.574} \\
On-chip Power (W) & 7.768 & 15.602 & 18.004 & {15.883} \\
\bottomrule
\vspace{-25pt}
\end{tabular}%
}
\end{table}

\textbf{Implementation.}
We build a full-stack simulation framework that models both the frontend system behavior and the backend hardware execution.
The frontend simulates an LLM serving environment, supporting continuous batching and focusing only on decoding.
The backend implements a performance simulator for \proj-O and all baseline architectures, which computes the cycles of each kernel from its tiling on the array and records the resulting memory accesses under our workloads.
We validate it against RTL simulation of the FC and attention compute units across representative configurations: the outputs match a functional reference bit for bit, the completion cycles match our simulator exactly, and post-synthesis timing meets the 500\,MHz clock. 
We implement \proj and all baselines in SystemVerilog and synthesize them using Synopsys Design Compiler with the TSMC 28nm standard-cell library to obtain area overhead, leakage power, and dynamic power.
The on-chip buffers are evaluated using CACTI 7.0~\cite{rajeev2017cacti7}, while off-chip memory behavior and energy are modeled with DRAMSim3~\cite{li2020dramsim3}, driven by the access traces of our simulator.
To ensure a fair comparison, all baseline accelerators are evaluated using the same methodology.
The hardware configurations for \proj and all baseline architectures are listed in Table~\ref{tab:config}.

\begin{figure}[t]
    \centering
    \includegraphics[width=\linewidth]{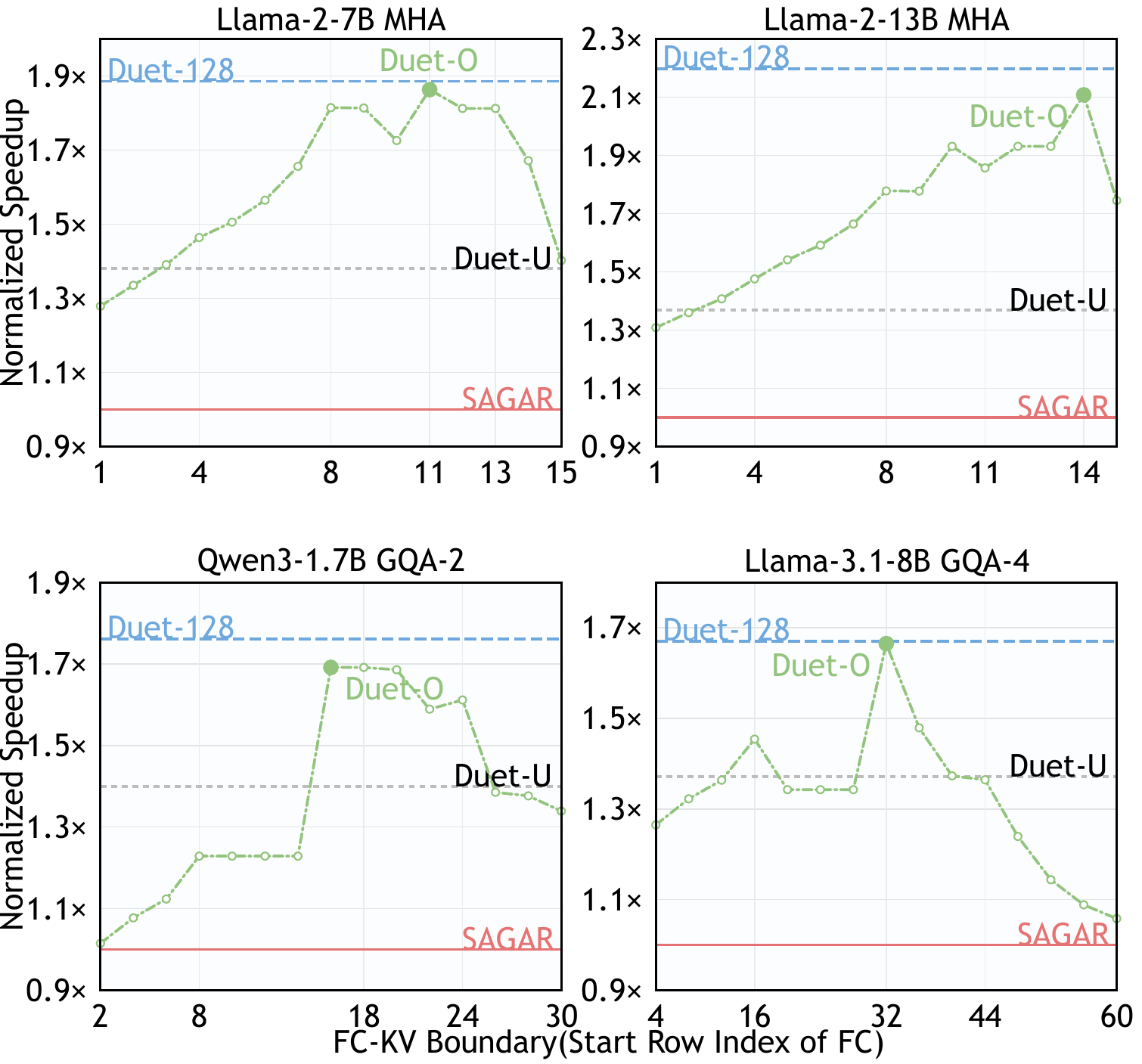}
        \vspace{-20pt}
    \caption{Speedup over SAGAR across FC--KV boundaries. The $x$-axis gives the row at which the FC region begins, so moving right allocates more of the array to the KV layers.}
    \label{fig:dse_eval}
    \vspace{-10pt}
\end{figure}

\begin{figure*}[t]
    \centering
    \includegraphics[width=0.99\textwidth]{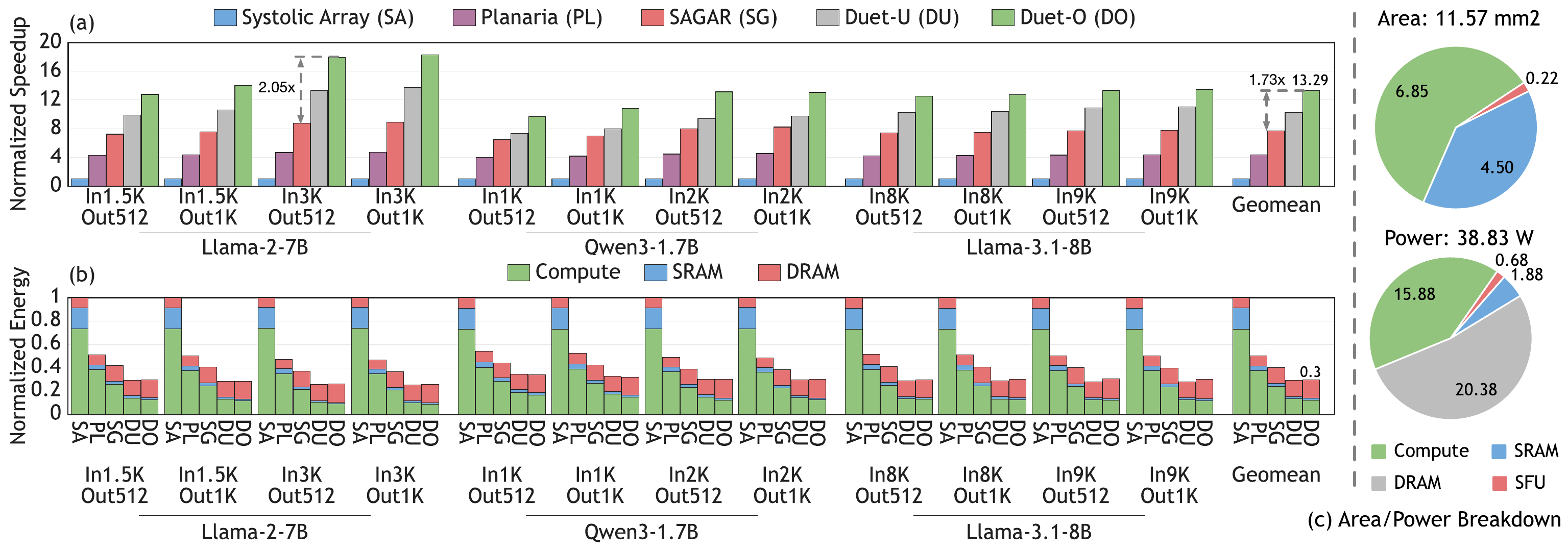}
        \vspace{-10pt}
    \caption{(a) End-to-end decoding speedup and (b) normalized energy at batch size 128. Speedup is normalized to SA within each workload, while energy is reported relative to SA for the corresponding model, input-length, and output-length configuration. (c) Area and power breakdown of \proj-O, including DRAM power.}
    \label{fig:normalized_speedup}
    \vspace{-15pt}
\end{figure*}

\textbf{Models and Workloads.}
We evaluate the design-space exploration on Llama-2-7B~\cite{touvron2023llama2}, Llama-2-13B~\cite{touvron2023llama2}, Qwen3-1.7B~\cite{yang2025qwen3}, and Llama-3.1-8B~\cite{llama2024llama3}.
Decoding cost is determined by sequence length rather than by token content, so we evaluate over a sweep of input lengths $S_{in}$ and output lengths $S_{out}$ chosen to span typical serving workloads.

\subsection{Design-Space Exploration Results}
\label{subsec:dse_eval}

Figure~\ref{fig:dse_eval} presents the outcome of the co-design exploration of Section~\ref{sec:codesign}.
Each point is obtained by fixing the FC--KV boundary at a given row, searching the FC partition under the alignment constraints of Section~\ref{subsec:dse}, and reporting the best layout found; the batch size is $256$ throughout.
Moving right along the x-axis lowers the boundary, giving the KV layers more rows, from a single attention fragment at the far left.

The curves share a common shape: speedup rises with the boundary, peaks, and then falls.
The rise comes from the pipeline becoming balanced.
With few rows given to attention, the KV stage bounds the pipeline and the FC region waits; each additional attention fragment shortens that stage.
Past the peak the balance reverses.
Attention has as many rows as its fragment budget can supply, so further rows do not shorten it, while the FC region has lost the rows and the reuse it needs and now bounds the pipeline instead.
The peak is therefore the balance point of Section~\ref{subsec:dse}, and it moves right as the group size grows, from row $11$ under Llama-2-7B as MHA model to row $32$ under LLama-3.1-8B as a GQA-4 model, since wider attention fragments cover more rows within the same budget.

\proj-O achieves speedups of $\mathbf{1.86\times}$, $\mathbf{2.11\times}$, $\mathbf{1.69\times}$, and $\mathbf{1.67\times}$ over SAGAR on Llama-2-7B, Llama-2-13B, Qwen3-1.7B, and Llama-3.1-8B respectively.
Two factors contribute.
First, inner-block pipelining overlaps FC and KV execution, which is what lifts every point of the curve above the flat SAGAR line.
Second, the non-uniform placement matches fragment height to the KV layers' $M$, which is what shapes the curve: at boundaries where the two are mismatched, part of the array idles and the speedup falls away from the peak.
\proj-U, the uniform placement of Section~\ref{subsec:uniform}, runs the two layer types serially and therefore appears as a flat line, showing what the same fragment budget yields without pipelining.

\proj-128, the fully flexible array with a fission line at every row, upper-bounds what any placement can achieve.
\proj-O tracks it closely, retaining $98.79\%$, $95.90\%$, $96.01\%$, and $99.66\%$ of its performance on the four models.
The shortfall comes from the coarser attention fragments that a reduced line count imposes: with fewer fragments available, some KV work runs on fragments taller than its $M$ and leaves rows idle.
In exchange, \proj-O needs only 24 fission lines instead of 128, about one fifth, and cuts SRAM accesses by $5\times$.

\subsection{End-to-end Performance}
\label{subsec:e2e}
We compare the end-to-end performance of \proj with baselines on different workloads at batch size $128$, as shown in Figure~\ref{fig:normalized_speedup}.
Speedup and energy are normalized to the systolic-array baseline for each workload.

\textbf{Speedup.}
Figure~\ref{fig:normalized_speedup}(a) presents the end-to-end decoding speedup.
Overall, \proj-O achieves average speedups of $\mathbf{13.29\times}$, $\mathbf{3.05\times}$, and $\mathbf{1.73\times}$ compared to SA, Planaria, and SAGAR.
Specifically, Planaria and SAGAR provide average speedups of $4.35\times$ and $7.68\times$ compared to SA, which can be attributed to more efficient KV-layer mapping, as discussed in Section~\ref{subsec:tiling}.
\proj-U achieves a $10.23\times$ speedup over SA and a $1.33\times$ speedup over SAGAR.
This improvement mainly arises because SAGAR supports two-dimensional reconfiguration, whereas \proj-U specializes in one-dimensional row-wise fission.
With the optimized placement and the inner-block pipeline, \proj-O gains a further $\mathbf{1.30\times}$ geomean speedup over \proj-U; the ablation below separates the two.

\begin{figure}[t]
    \centering
    \includegraphics[width=\linewidth]{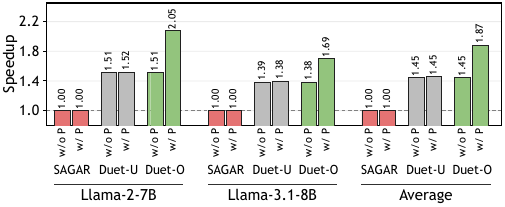}
    \vspace{-15pt}
    \caption{Speedup over SAGAR without (w/o P, hatched) and with (w/ P) the inner-block pipeline, at batch size 256 and 512 output tokens with 3,050-token (Llama-2-7B) and 8K-token (Llama-3.1-8B) contexts.}
    \label{fig:ablation}
    \vspace{-10pt}
\end{figure}

\label{subsec:ablation}\textbf{ Ablation.}
Fig.~\ref{fig:ablation} attributes these gains by running SAGAR, \proj-U, and \proj-O with and without the inner-block pipeline.
Without the pipeline, fine-grained fission gives $1.45\times$ over SAGAR on average for both the uniform and the non-uniform placement.
The pipeline helps only on the non-uniform placement: it adds nothing to SAGAR and only $1.00\times$ to \proj-U, whereas it raises \proj-O from $1.45\times$ to $1.87\times$.
With a few uniformly placed fission lines, every fragment has the same height, so the small operations of a pipeline stage, the per-request KV GEMVs, fill only part of their fragments and leave many PEs idle; running two stages concurrently therefore frees no usable resources (Section~\ref{subsec:uniform}).
The non-uniform placement instead matches fragment heights to these operations, so the pipeline and the placement must be designed together.
\proj-U resembles a GPU with identically provisioned SMs, on which pipelining is nearly ineffective; this is one reason software overlap such as NanoFlow~\cite{zhu2025nanoflow} falls short.

\begin{figure*}[t]
    \centering
    \includegraphics[width=\textwidth]{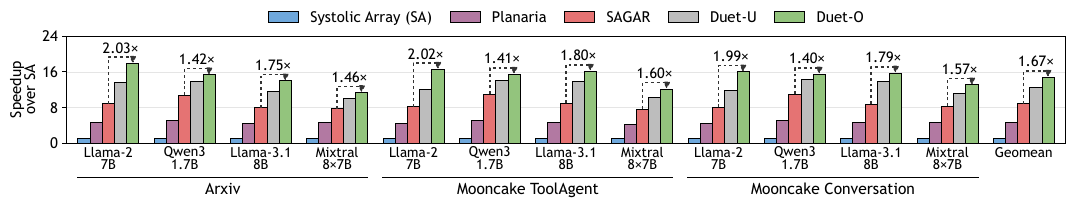}
    \vspace{-22pt}
    \caption{Speedup over SA on three serving traces. Dashed arrows mark the speedup of \proj-O over SAGAR.}
    \label{fig:speedup_real_traces}
    \vspace{2pt}
    \includegraphics[width=\textwidth]{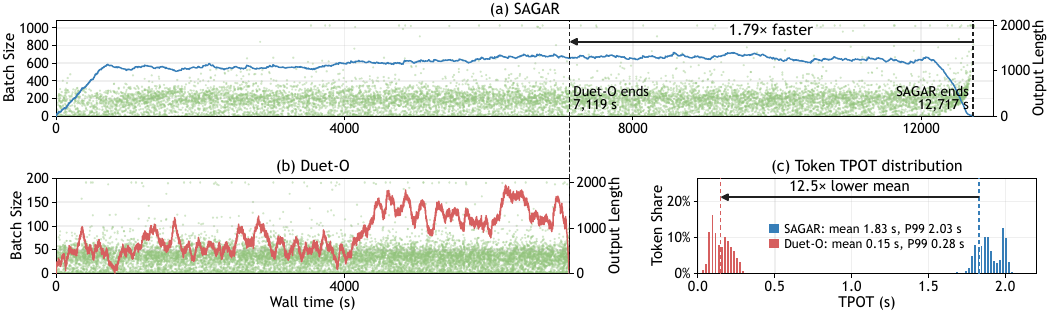}
    \vspace{-22pt}
    \caption{Llama-3.1-8B serving Mooncake Conversation. (a) SAGAR and (b) \proj-O on the same wall-time scale: active batch size (line, left axis) and each request's output length at its completion time (dots, right axis); dashed lines mark when each design finishes. (c) Per-token TPOT distribution.}
    \label{fig:batch_fluctuation}
    \vspace{-10pt}
\end{figure*}

\textbf{Energy Efficiency}.
As shown in Figure~\ref{fig:normalized_speedup}(b), \proj-O reduces the energy consumption by $\mathbf{70.25\%}$, $\mathbf{40.70\%}$ and $\mathbf{25.99\%}$ over systolic array, Planaria and SAGAR, respectively.
Compared to SAGAR, \proj-O reduces compute and SRAM energy by $\mathbf{49.1\%}$ and $\mathbf{40.1\%}$ on average, respectively.
These reductions primarily stem from \proj-O's non-uniform placement, which decreases the total number of fragments, enhances array utilization in the KV layer, and creates more opportunities for data reuse in the FC layer.
\proj-O consumes 2.04\% more energy than \proj-U, and the difference is confined to DRAM: micro-batching reloads the FC weights once per micro-batch, and those additional fetches go off chip {(Section~\ref{subsec:sensitivity})}.
In exchange it is $1.30\times$ faster, trading a small energy increase for a large latency reduction.

\subsection{Area and Power Analysis}
Table~\ref{tab:config} summarizes the common hardware settings and compares the area and on-chip power of \proj-O with those of the baseline architectures.
All three reconfigurable architectures have larger areas and higher on-chip power than SA because of the design for reconfiguration.
Planaria has a larger area than SAGAR mainly because it uses more complex compute and routing structures to support its flexible datapath.
SAGAR and \proj-O both employ more lightweight reconfiguration mechanisms.
Compared with SAGAR, \proj-O has a slightly smaller area and lower on-chip power consumption, since SAGAR supports both row-wise and column-wise reconfiguration whereas \proj-O specializes in row-wise fission.

Figure~\ref{fig:normalized_speedup}(c) presents the area and power breakdown of \proj-O.
Compute and SRAM together account for roughly $98\%$ of the $11.57$\,mm$^2$ area.
Power tells a different story.
DRAM alone accounts for $20.38$\,W of the $38.83$\,W total, more than half, with compute at $15.88$\,W and the remaining units under $3$\,W combined.
This confirms at the circuit level what Section~\ref{sec:codesign} argued from the workload: off-chip traffic, not arithmetic, is the resource that decoding is short of, which is why the fragment budget is bounded by bandwidth rather than by area.

\subsection{ Production Serving Traces}
\label{subsec:realistic}

We replay three serving traces.
Mooncake ToolAgent and Conversation~\cite{qin2024mooncake} keep their real arrival timestamps and input and output lengths; Arxiv~\cite{cohan2018arxiv} has no timestamps, so we generate Poisson arrivals at a rate tuned to the Mooncake traces.
Under continuous batching~\cite{yu2022orca,kwon2023efficient_vllm}, requests join and leave the batch at every iteration, so the batch size and context lengths vary over time.
We serve Llama-2-7B, Qwen3-1.7B, Llama-3.1-8B, and the MoE model Mixtral-8$\times$7B~\cite{jiang2024mixtralexperts}, assuming evenly activated experts.

As shown in Fig.~\ref{fig:speedup_real_traces}, \proj-O achieves average speedups of $14.85\times$, $3.17\times$, and $1.67\times$ over SA, Planaria, and SAGAR, and outperforms \proj-U on every pair, so the pipeline gain persists under dynamic batching.
On Mixtral-8$\times$7B, \proj-O achieves $1.46$--$1.60\times$ ($1.54\times$ on average) over SAGAR and $1.16\times$ over \proj-U.
Under imbalanced expert activation~\cite{huang2025mixturecompressormixtureofexpertsllms}, rarely activated experts see small batches and become more GEMV-like, which may reduce the end-to-end gain.
As in Fig.~\ref{fig:normalized_speedup}, these speedups are measured on the total time to serve each trace; Fig.~\ref{fig:batch_fluctuation} shows that per-token latency differs far more.
\proj-O finishes the trace $1.79\times$ earlier.
Because each SAGAR iteration is slower, requests accumulate and SAGAR batches 592 requests on average, against 84 for \proj-O; each iteration then takes 1.36\,s instead of 0.11\,s, and every token in the batch waits for it.
The mean TPOT of \proj-O is thus $12.5\times$ lower (0.15\,s versus 1.83\,s, with P99 0.28\,s versus 2.03\,s), which is where \proj-O matters most for serving.
Its batch still exceeds 40 for 88\% of the time, enough to fill the pipeline.

\begin{figure*}[t]
    \centering
    \includegraphics[width=\textwidth]{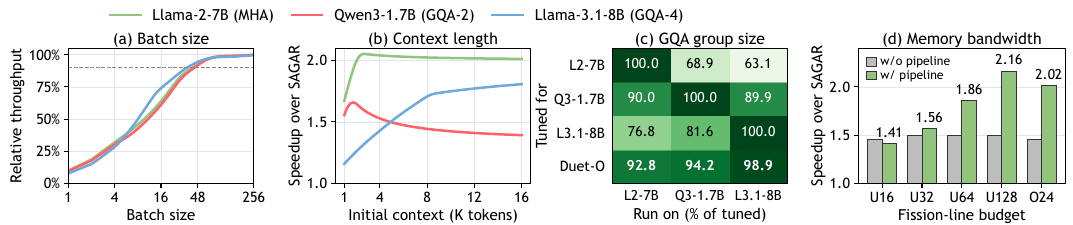}
    \vspace{-15pt}
    \caption{Sensitivity of \proj-O on Llama-2-7B (MHA), Qwen3-1.7B (GQA-2), and Llama-3.1-8B (GQA-4). (a) Throughput relative to peak. (b) Batch 128, 1K output tokens. (c) Each model's performance (column) on the placement tuned for each model (row), relative to its own tuned placement. (d) Mooncake ToolAgent; U$n$: uniform placement with $n$ fission lines; O24: \proj-O with 24 fission lines.}
    \label{fig:sensitivity}
    \vspace{-10pt}
\end{figure*}

\subsection{ Sensitivity Studies}
\label{subsec:sensitivity}

\textbf{Batch Size.}
Performance is stable across batch sizes and models (Fig.~\ref{fig:sensitivity}(a)): beyond a batch of about 48, throughput exceeds 90\% of the peak, since the FC layers already saturate their fragments and the attention cost of each request is independent of the batch size.
Small batches have little weight reuse and too few micro-batches to fill the pipeline, reaching only 43--66\% of the peak at batch sizes 8 and 12; batches below 32 therefore run without the pipeline.

\textbf{ Weight Reload.}
Micro-batching reloads the FC weights once per micro-batch: on Mooncake ToolAgent with batch 128 and micro-batches of 32, the weight traffic grows by $3.89\times$.
The KV stream yields part of its bandwidth to this traffic, which slightly slows the KV stage; the slowdown is hidden behind the FC stages of the pipeline, a trade-off that still yields a net latency reduction.
The traffic stays modest because the KV cache dominates: the weights are only about 5\% of the original DRAM traffic, so DRAM dynamic energy rises by about 15\% on this trace, and the total energy only by the 2.04\% over \proj-U reported in Section~\ref{subsec:e2e}.
Smaller micro-batches, however, lower the arithmetic intensity of the FC stage, which together with the poor pipeline fill above leads \proj to enable the pipeline only for batches of 32 or more and otherwise execute the two stages sequentially.

\textbf{Context Length.}
Context length matters more and interacts with the GQA group size $G$ (Fig.~\ref{fig:sensitivity}(b)): a longer context lengthens only the KV stage, and the smaller $G$ is, the earlier the two stages balance.
Llama-2-7B (MHA, $G{=}1$) reaches $2.05\times$ at 2.6K tokens and stays near $2.0\times$, whereas Llama-3.1-8B ($G{=}4$) is still approaching balance at 16K, rising steadily from $1.16\times$ to $1.81\times$.
Model size matters as well: the small FC layers of Qwen3-1.7B ($G{=}2$) are balanced already at about 1.75K, where it peaks at $1.66\times$; beyond that the KV stage dominates and the speedup declines to $1.39\times$ at 16K.

\textbf{ GQA Group Size.}
A placement tuned for one model can lose much of its performance on others (Fig.~\ref{fig:sensitivity}(c)): the one tuned for Llama-2-7B keeps only 68.9\% and 63.1\% on Qwen3-1.7B and Llama-3.1-8B.
\proj-O keeps 92.8\%, 94.2\%, and 98.9\%, so a single placement serves all three models.

\textbf{Memory Bandwidth.}
Each fission line opens a fragment that must be fed from memory, so the DRAM bandwidth bounds how many fission lines are useful; we therefore sweep the fission-line budget as a proxy for the bandwidth (Fig.~\ref{fig:sensitivity}(d)).
Uniform placements need 128 lines to reach $2.16\times$, whereas the non-uniform placement of \proj-O reaches $2.02\times$ with only 24, about one fifth of the bandwidth demand; without the pipeline, even U128 stays at $1.50\times$.
The FC and KV streams time-multiplex the unmodified DRAM: in each pipeline step, the KV stream yields part of its bandwidth to prefetch the double-buffered FC weights in long bursts, which DRAMSim3 confirms complete within each buffer window.

\subsection{ Comparison with Heterogeneous Hardware}

\label{subsec:hetero}
We compare \proj-O with the heterogeneous design that motivates it (Section~\ref{subsec:prior_hetero}): two independent engines, a KV engine and an FC engine, that together hold the same $128\times128$ PEs, on-chip buffer, DRAM capacity, 1\,TiB/s of bandwidth, and INT8 precision as \proj-O (Table~\ref{tab:hetero}).
The split is fixed in hardware for all models, and we run it without and with the pipeline of \proj.  
 
\begin{figure}[t]
    \centering
    \includegraphics[width=\linewidth]{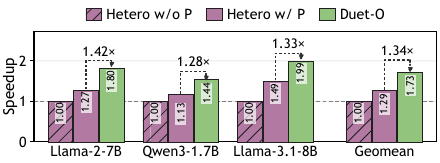}
    \vspace{-15pt}
    \caption{Speedup over the heterogeneous design without the pipeline (Hetero w/o P); dashed arrows mark the speedup of \proj-O over the pipelined heterogeneous design (Hetero w/ P).}
    \label{fig:hetero}
    \vspace{-10pt}
\end{figure}

Fig.~\ref{fig:hetero} shows that the heterogeneous design without the pipeline performs poorly, since one engine always sits idle while the other works.
The pipeline improves it by $1.13$--$1.49\times$, yet a large gap remains: the hardware split fixes how much compute and bandwidth each engine owns and cannot be reconfigured, so it cannot follow the FC and KV demands as they shift with the model, context, and batch, and whichever engine finishes first waits for the other.
With the same total resources, \proj-O is $1.28$--$1.42\times$ ($1.34\times$ on average) faster than the pipelined heterogeneous design, because it reassigns the rows of one array and shares one memory system between the two stages.
This comparison is conservative for \proj: the heterogeneous baseline's engines are separate chips that must exchange activations at every stage, and we do not charge it for the interconnect, packaging, or duplicated control.

\begin{table}[t]
\centering
\caption{Resources of the heterogeneous design and \proj-O.}
\vspace{-8pt}
\label{tab:hetero}
\resizebox{0.98\columnwidth}{!}{%
\begin{tabular}{lccc}
\toprule 
 & \textbf{KV Engine} & \textbf{FC Engine} & \textbf{Total} \\
\midrule
Heterogeneous & $32\times128$, 768\,GiB/s & $96\times128$, 256\,GiB/s & $128\times128$, 1\,TiB/s \\
\proj-O & \multicolumn{2}{c}{One shared array and DRAM} & $128\times128$, 1\,TiB/s \\
\bottomrule
\end{tabular}%
}
\vspace{-10pt}
\end{table}

\subsection{ Generality}

\label{subsec:generality}
\textbf{ Speculative Decoding.}
Speculative decoding~\cite{speculative_decoding} drafts tokens with a small model and verifies several at once with a large one.
On Mooncake ToolAgent with Qwen1.5-1.8B drafting four steps and Qwen1.5-14B~\cite{qwen1.5} verifying four tokens, \proj-O achieves $1.95\times$ and $1.67\times$ over SAGAR in drafting and verification (acceptance rates not modeled); more candidates make verification GEMM-like and shrink the gain.

\textbf{ Diffusion Decoding.}
Diffusion LLMs~\cite{chen2025dpad,wei2026optimus} decode a block of tokens over several denoising passes.
On SDAR-1.7B-Chat~\cite{cheng2025sdarsynergisticdiffusionautoregressionparadigm} (four-token blocks, four passes each), \proj-O achieves a $1.31\times$ geomean speedup over SAGAR across batch sizes of 128--192 and 8K--20K cached prefixes.

\section{Conclusion}
We presented \proj{}, a hardware--software co-design that harmonizes the compute and memory demands of LLM decoding on a single array.
\proj{} combines a fissionable systolic array that partitions into fragments matched to the shared-weight FC and private-KV attention layers, an inner-block pipeline that overlaps the two within a block, and a placement search that keeps the pipeline balanced.
Evaluations show that \proj{} achieves average speedups of 13.29$\times$ over the systolic array and 1.73$\times$ over SAGAR~\cite{samajdar2022self}, while reducing energy by 70.25\% and 25.99\%, respectively.
These results show that adapting the resource split within one array, rather than duplicating specialized devices, is an effective foundation for decoding-oriented accelerators.

\section*{Acknowledgment}
This work was supported in part by NSF-2112562 and ARO W911NF-23-2-0224.
The authors sincerely thank the anonymous reviewers for their constructive feedback and valuable suggestions that greatly improved the quality of this work.

\bibliographystyle{IEEEtranS}
\bibliography{refs}

\section*{Appendix}
\noindent\textbf{AI Use.}
AI tools were used for grammar and clarity editing of author-written text throughout the manuscript, and AI coding assistants were used to assist with software development for the simulation framework.
AI tools were also used to assist with plotting figures.
All research ideas, the architectural design, the inner-block pipeline, the scheduling and placement-search algorithms, the simulator implementation and validation, the experimental evaluation, and all conclusions were developed and verified by the authors.
The final manuscript, simulator, and all figures were written, designed, validated, and finalized by the authors, who take full responsibility for the content of this paper.

\end{document}